\documentclass[letterpaper,10pt,conference]{ieeeconf}
\IEEEoverridecommandlockouts
\usepackage[T1]{fontenc}

\usepackage{amsmath,amssymb,amsthm}
\usepackage{microtype}
\usepackage[hidelinks]{hyperref}
\hypersetup{pdftitle={Control of Certified Theory Development: Reachability and Input Realization},pdfauthor={Hyuntae Kim}}
\newtheorem{theorem}{Theorem}
\newtheorem{proposition}{Proposition}
\newtheorem{problem}{Problem}
\DeclareMathOperator{\En}{En}
\DeclareMathOperator{\Fin}{Fin}
\DeclareMathOperator{\Cn}{Cn}
\newcommand{\calP}{\mathcal P}
\newcommand{\calL}{\mathcal L}
\newcommand{\calS}{\mathcal S}
\newcommand{\calR}{\mathcal R}
\newcommand{\calH}{\mathcal H}
\title{Control of Certified Theory Development:\\Reachability and Input Realization}
\author{Hyuntae Kim\thanks{H. Kim is with the Department of Mechanical Engineering, University of Maryland, 2181 Glenn L. Martin Hall, 4298 Campus Drive, College Park, MD 20742, USA (e-mail: htkim26@umd.edu).}}
\begin{document}
\maketitle
\thispagestyle{empty}
\pagestyle{empty}

\begin{abstract}
We cast certified theory development as discrete graph control. A state is a finite dependency graph; an admissible input appends a certified vertex referencing existing vertices. Certificates may recurse internally, while installation dependencies remain causal. For a finite specification, we characterize target reachability, realize winning module-selection policies, and compile an exact finite command abstraction with certified refinement. Local contracts remain exact under interface-compatible downstream changes without an ordinary return path into the reused component. Fixed-point feedback reaches every reachable target in finitely many updates. A transitive-closure instance has a strict two-update gap.
\end{abstract}

\section{Introduction}
We model mathematical theory development as a monotone graph-growth process in which stored results become dependencies of later certified updates. We ask which intermediate results to install, and in what causal order, to reach a target. Thus the controlled quantity is the set of directly reusable certified results, not logical truth.

An input proposes a node, selects existing parents, and supplies a certificate accepted by a fixed verifier. A finite specification restricts one-update certificate structures. Hence a derivable result may be unavailable in one step, while installing a helper can activate a later command.

Graph transformation and feedback refinement address evolving discrete structures \cite{klavins,xu,reissig}, and delete-relaxed planning addresses monotone reachability \cite{ff}. Automated reasoning develops proof plans and lemmas \cite{bundy,hipster,ta,cclemma,lego}; cyclic systems and automata represent recursive certificates by finite graphs and decide their progress condition \cite{afshari,dasde,cypress}, while truth-maintenance and compositional games summarize dependencies \cite{atms,watanabe}. We add causal graph-input realization, exact abstraction/refinement, downstream reuse, and target-reaching feedback.

We define a certificate-constrained graph plant, establish bidirectional transformations between winning controller policies and causal inputs (with winning opponent policies yielding finite obstruction certificates), and compile an exact command abstraction with refinement and finite-time feedback. The abstraction preserves finite candidate-label trajectories and binds commands to graph vertices. A transitive-closure instance gives a strict two-update gap.

\section{Certified Theory-Development Plant}
\label{sec:plant}
\subsection{Graph State and Admissible Inputs}
The plant state $G$ is a finite directed acyclic graph with vertex set $V(G)$. Each vertex $v$ stores a certified label $\phi_v$; its incoming edges identify the vertices referenced by the certificate. Labels are closed formulas without free variables or certificate-local temporary parameters. Distinct vertices may carry the same label through different certificates. Write $K(G)=\{\phi_v:v\in V(G)\}$ for the installed labels.

An input $u=(\ell,P,\pi)$ specifies a label $\ell$, its exact parent set $P\subseteq V(G)$, and a certificate $\pi$. A fixed verifier $\mathsf C$ checks $\pi$ against prescribed rules and axioms. Soundness means that every accepted certificate establishes its label from its recorded parents. An accepted input produces
\begin{equation}
 G\xrightarrow{u}G\oplus u
 \label{eq:update}
\end{equation}
by adding a fresh occurrence of $\ell$ with certificate $\pi$ and incoming edges from $P$. Each accepted update is one installation; the target $g$ is reached when installed. Certification and acyclicity are preserved, although the state space is generally infinite.

The controlled variable is installed-label availability, not logical truth. Let $\Cn(K)$ be all formulas derivable from $K$ under the fixed rules and axioms. Installation makes one label directly referenceable but preserves this closure:
\[
\Cn(K(G\oplus u))=\Cn(K(G)).
\]
A finite input specification restricts one-update certificate composition. With unrestricted certificate composition accepted by the verifier, helper certificates can be inlined into a single target update. Thus the plant evolves by exposing already derivable labels as reusable dependencies rather than by enlarging the underlying logical closure.

\subsection{Certificate Modules and Recursive Validity}
Complex inputs are assembled from blocks with an output interface, continuation ports, and external dependencies. Compatible ports form a certificate if finite branches end at verified terminals or declared external-support leaves, recursive branches satisfy the progress condition, and the concrete dependency graph remains acyclic.

An interface is a sequent $\Gamma\Rightarrow\Delta$: temporary assumptions $\Gamma$ must establish a conclusion in $\Delta$. If repeated assumptions matter, their occurrences are recorded separately. An \emph{installable entry} $\Rightarrow\ell$ has no temporary assumptions and represents installation of label $\ell$. The finite sets $\calL$, $\calS$, and $\calR$ contain candidate labels, typed interfaces, and verified finite acyclic blocks; interfaces retain all binding and rule constraints. For every $\ell\in\calL$, including $g$, put $s_\ell=(\Rightarrow\ell)\in\calS$, and set $\calP=(\calL,\calS,\calR)$.

A block $r\in\calR$ has output $s(r)$, a finite occurrence-indexed continuation-port list $O(r)$, and external requirements $D(r)\subseteq\calL$. Ports are internal obligations; labels in $D(r)$ require independent certificates. A certificate with unbound supports is \emph{relative}; binding them to graph vertices makes it concrete. Empty $O(r)$ may still require $D(r)$; if both are empty, $r$ is a verified terminal. All recursion is exposed through ports, so blocks are acyclic.

Recursive networks need a monitor to exclude nonproductive loops. In the cyclic-proof system, a trace follows formula occurrences and designated steps mark progress. A regular certificate is a finite cyclic graph. Acceptance requires finite branches to end at verified terminals or permitted external-support leaves and every infinite branch to admit a suffix with a branch-dependent trace containing infinitely many designated progress steps. We assume an effective finite-state $\omega$-regular monitor recognizes this condition~\cite{afshari}.

We assume support monotonicity and dependency reuse, supplied logically by weakening and contraction. Every port records a full target interface, a checked capture-avoiding substitution, a trace map with progress marks, and any return edge; these data encode all connection constraints and preserve verifier checks and branchwise trace semantics under matching attachment. Copies rename local variables to avoid collisions. Any certified vertex carrying a required label may supply it, and replacement by another such vertex preserves acceptance.

\subsection{One-Update Availability and Target Reachability}
Graph-dependent labels belong to $\calL$; fixed background facts lie outside it, have self-contained certificates derived from the same axioms, and require no graph vertex. A graph is compatible when its certificates use the same verifier, axioms, and background. The abstract planning state is
\begin{equation}
 \alpha_{\calP}(G)=K(G)\cap\calL.
 \label{eq:abstraction}
\end{equation}
For a compatible initial graph $G_0$, put $K_0=\alpha_{\calP}(G_0)$.

For $K\subseteq\calL$, a module is a finite rooted block network whose external supports lie in $K$ and whose recursive branches progress. At $s_\ell$ with $\ell\in K$, it may end at an \emph{installed-label terminal}, later bound to an existing vertex carrying $\ell$. Finite branches end at verified terminals, installed-label terminals, or permitted external-support leaves; infinite branches satisfy the progress condition. The one-update enabled-set operator is
\begin{equation}
 \En_{\calP}(K)=\{\ell\in\calL:
       \text{a module over $K$ has root }s_\ell\}.
 \label{eq:enabled}
\end{equation}
Installed-label terminals give $K\subseteq\En_{\calP}(K)$; $\En_{\calP}(K)\setminus K$ contains the newly installable labels.

At compatible $G$, $(\ell,P,\pi)$ is $\calP$-admissible if $\ell\in\calL$, $\pi$ is represented by a module rooted at $s_\ell$ over $\alpha_{\calP}(G)$, each external-support leaf or installed-label terminal is bound to an existing occurrence, and the referenced-occurrence set is exactly $P$.

\begin{problem}[Certified target-reaching inputs]
\label{prob:synthesis}
Given compatible $G_0$, target $g\in\calL$, and finite $\calP$, construct a finite sequence of $\calP$-admissible inputs reaching $g$, each using existing parents, or report failure within $\calP$. An initially installed target requires no input.
\end{problem}
Failure is relative to $\calP$. An application supplies the specification, background certificates, and progress monitor, verifies the composition hypotheses, and receives module connections, input certificates, and a causal installation order.

\section{Causal Reachability and Input Realization}
Reachability becomes a finite module-selection game. The controller selects blocks; a universal branch selector chooses an unresolved continuation or dependency. This opponent is not a disturbance. A winning policy validates every branch and keeps installations causal.

\subsection{A Module-Selection Game}
At interface $s$, the controller selects a local block $r$ with output $s$. The opponent selects an internal continuation in $O(r)$ or an external dependency $\ell\in D(r)$. Internal continuation edges, called ordinary edges below, carry trace maps. An external dependency creates a \emph{certification edge} to $s_\ell$: the dependent label needs a separate certificate, and neither the caller's temporary assumptions nor its progress can justify that installation. Certification edges carry no trace map and reset the ordinary trace.

At an installable entry $s_\ell$ with $\ell\in K_0$, the controller may terminate at the initially installed vertex. A selected block with $O(r)=D(r)=\varnothing$ terminates successfully. A finite maximal play fails at $s$ if neither a legal installed-label terminal nor a selectable block is available. A finite rooted \emph{policy graph} records one controller action at each interface--memory-state pair and retains every continuation or dependency that the opponent may select; the same interface may select different blocks in different memory states.

Two temporal requirements separate certificate recursion from installation order. Let $\mathcal E_{\rm c}$ be the set of certification edges. The condition $\Fin(\mathcal E_{\rm c})$ permits only finitely many inter-update dependencies on an infinite branch, excluding cyclic installation. The condition $\mathsf{Prog}$ requires the remaining within-certificate recursion to progress indefinitely. Thus
\begin{equation}
 \Omega=\Fin(\mathcal E_{\rm c})\wedge\mathsf{Prog}.
 \label{eq:omega}
\end{equation}
A policy is winning when every finite maximal play ends at a legal terminal and every infinite play satisfies $\Omega$; an accepted policy graph obeys the same condition. The first factor enforces causal installation and the second validates internal recursion. Finite-state monitors recognize the eventual absence of certification edges and recurring internal progress. Formally, $\Fin(\mathcal E_{\rm c})$ is co-B\"uchi and $\mathsf{Prog}$ is $\omega$-regular, so $\Omega$ is $\omega$-regular.

\subsection{Causal Reachability and Certified Realization}
\begin{theorem}[Causal reachability and certified input realization]
\label{thm:control}
For Problem~\ref{prob:synthesis}, the target $g$ is reachable if and only if the module-selection game from $s_g$ admits a finite-memory winning policy. More precisely, the following maps can be computed.
\begin{enumerate}
\item Every finite-memory winning policy from $s_g$ yields a finite $\calP$-admissible input sequence reaching $g$. Each input uses existing parent occurrences and a certificate accepted at installation. Accepted recursive cycles remain inside individual certificates, whereas installation dependencies are acyclic.
\item Every finite $\calP$-admissible input sequence reaching $g$ yields a finite-memory winning policy from $s_g$.
\end{enumerate}
The finite-state game is decidable; when $g$ is unreachable, a winning opponent policy is a finite obstruction certificate relative to $\calP$.
\end{theorem}

\begin{proof}
\emph{Finite-policy synthesis.}
The supplied monitor for $\mathsf{Prog}$ and a co-B\"uchi monitor form an effective $\omega$-regular monitor for $\Omega$. The finite cyclic-proof regularization and decidability construction of~\cite[Thm.~6.3, Cor.~6.1]{afshari} applies to the supplied finite derivation data. Determinize the effective monitor for $\Omega$, take its product with the finite game graph, and solve the resulting parity game. The monitor state supplies controller memory, while the accepted language still permits the witnessing trace to depend on the complete branch. A controller win gives a finite accepted policy graph.

\emph{Certified input realization.}
We convert a winning policy into inputs by separating certificate-internal recursion from dependencies on separately certified labels. No reachable strongly connected component of the policy graph can contain a certification edge: such a cycle could repeat forever and violate $\Fin(\mathcal E_{\rm c})$. Conversely, without such a cycle every infinite path contains only finitely many certification edges since the finite policy graph has an acyclic SCC quotient.

Split the policy graph at certification edges. The original target root and every downstream certification target become module roots; each upstream module retains a placeholder for the required independent label. Infinite paths within a module inherit a progressing trace, and each placeholder is independent of the caller's temporary assumptions.

For each module, replace placeholders by labelled external-support leaves. Leaves labelled in $K_0$ may bind immediately to initial vertices; other initially available labels may remain unused. Preserve boundary maps and rename local variables to avoid collisions. The Section~\ref{sec:plant} assumptions yield a regular certificate relative to its external labels; composition with independently certified labels occurs only at these leaves.

A module depends on every downstream certification target reached from its root by zero or more ordinary edges followed by a certification edge; a dependency cycle would induce a policy-graph cycle containing a certification edge. Process modules topologically and bind each external-support leaf to an initial or earlier-installed vertex, obtaining each input's parents and certificate. Keep duplicate labels as separate occurrences; installed occurrences may later be reused.

Conversely, replace each installed-label use by a copy of its earlier module and rank copies by installation time. If $g\in K_0$, terminate at its initial vertex; otherwise stop at its first installation and expand noninitial required labels by earlier modules. Ordinary edges within a copied module preserve rank, whereas every edge introduced by replacing a noninitial installed-label use, and every certification edge, moves to an earlier installation rank. Hence only finitely many module copies are introduced; infinite branches eventually remain in one progressing module and finite branches terminate legally, yielding an accepted finite-memory policy graph.
\end{proof}

Thus winning policies and causal certified input sequences admit constructive transformations in both directions, while internal recursion remains separated from acyclic installation dependencies.

\section{Exact Finite Abstraction and Feedback}
\label{sec:abstraction}
Theorem~\ref{thm:control} solves reachability for one initial graph. For repeated planning and feedback, we compile an exact finite abstraction. An abstract command $h=(S,\ell)$, where $S$ is its required-label set, is enabled when all labels in $S$ are available; a retained certificate then refines this command to a concrete graph input that installs $\ell$.

\subsection{Local Contracts and Command Supports}
The internal module graph has an edge from $s(r)$ to each continuation interface in $O(r)$. Treat each strongly connected component $C$ as a reusable local subsystem, and let $X_C$ contain the interfaces outside $C$ reached by one internal edge. Recursion remains inside components, while the acyclic component quotient orders certificate construction.

A local contract summarizes what a component needs and leaves downstream. At $s\in C$, it is a pair $(D,E)$ of permitted support labels $D\subseteq\calL$ and unresolved boundaries $E\subseteq X_C$, stored with a verified local-network witness rooted at $s$. The network remains inside $C$ until its first boundary in $E$; its supports and installed-label terminals use labels in $D$. Finite internal branches terminate and infinite ones progress. The upper bounds $D$ and $E$ need not all be used. Each boundary retains the sequent, bindings, rule conditions, substitution, and trace map needed for reattachment.

For fixed $(D,E)$, local synthesis permits supports in $D$, treats exits in $E$ as open terminals, and rejects other exits. The local game checks all internal continuations. Let $\mathfrak C(s)$ retain one witness for each coordinatewise inclusion-minimal feasible pair.

A \emph{support for an interface $s$} is a candidate-label set sufficient to complete a module rooted at $s$; at an installable entry, such a support activates the corresponding compiled command. It combines the contract's required support labels with supports that satisfy its exits. Process components in reverse topological order. For each interface $s$, let $\mathfrak D(s)$ be its family of minimal supports, and let $\min_{\subseteq}$ retain inclusion-minimal sets. Choose one minimal exit support $S_e\in\mathfrak D(e)$ for each already processed exit $e$ and set
\begin{equation}
\mathfrak D(s)=\min_{\subseteq}
\left\{D\cup\bigcup_{e\in E}S_e:
\begin{array}{l}
(D,E)\in\mathfrak C(s),\\[-1mm]
S_e\in\mathfrak D(e)\quad(e\in E)
\end{array}\right\}.
\label{eq:supports}
\end{equation}
Keep one certificate witness per support and attach a fresh, variable-renamed copy of the downstream certificate at each exit occurrence. An empty $E$ contributes $D$; a required exit without a support contributes no feasible support. At installable entries, record
\begin{equation}
\calH_{\calP}=\{(S,\ell):\ell\in\calL,\ S\in\mathfrak D(s_\ell)\}.
\label{eq:compiled}
\end{equation}
For each $(S,\ell)\in\calH_{\calP}$, retain a certificate witness $\pi_{S,\ell}$ relative to $S$. The support records required labels; execution later binds them to graph vertices. All support members are required together, while different supports give alternative implementations.

\subsection{Exact Abstraction and Certified Refinement}
A symbolic state is a set $K\subseteq\calL$ of available candidate labels. If $S\subseteq K$, the command $h=(S,\ell)\in\calH_{\calP}$ can install $\ell$; thus
\begin{equation}
 K\xrightarrow{\,h\,}K\cup\{\ell\}
 \quad\Longleftrightarrow\quad S\subseteq K.
 \label{eq:abstract-update}
\end{equation}
A command with $\ell\in K$ is a self-loop in the set abstraction, although its concrete execution adds a fresh certified occurrence. The formal set $K$ lists support labels permitted during synthesis, whereas concrete execution uses the labels actually installed in $\alpha_{\calP}(G)$. Exhaustive module synthesis gives the same minimal supports, while contract compilation obtains them compositionally by union and inclusion pruning~\cite{atms}.

Compositional reuse fixes a local component while changing the certificate network beyond its boundaries. A \emph{downstream completion} $\mathcal B$ is a finite external block network, built with the same verifier, candidate labels, background certificates, and Section~\ref{sec:plant} connection conditions. It meets $C$ only through $X_C$, with no ordinary path back. External cycles are allowed, but a branch leaves $C$ at most once.

\begin{theorem}[Exact abstraction and certified input refinement]
\label{thm:compile}
The command system defined by $\calH_{\calP}$ and~\eqref{eq:abstract-update} is an exact finite abstraction of the admissible candidate-label dynamics. Compilation terminates and retains a certificate witness for each command. For every compatible graph $G$, put $K=\alpha_{\calP}(G)$.
\begin{enumerate}
\item \emph{Certified refinement:} every enabled command is concretely realizable. For $h=(S,\ell)$, choose one existing graph vertex carrying each label in $S$. Denote this choice by $\sigma:S\to V(G)$, with $\phi_{\sigma(a)}=a$ for every $a\in S$, and bind the witness's support labels to those vertices to obtain $\pi_{S,\ell}^{\sigma}$. Then
\begin{equation}
 u=(\ell,\sigma(S),\pi_{S,\ell}^{\sigma})
 \label{eq:input-refinement}
\end{equation}
is a $\calP$-admissible input and
\begin{equation}
 \alpha_{\calP}(G\oplus u)=K\cup\{\ell\}.
 \label{eq:refinement-step}
\end{equation}
\item \emph{Abstraction completeness:} every concrete $\calP$-admissible input is represented abstractly. For a $\calP$-admissible input $u=(\ell,P,\pi)$, let $A$ be the labels actually used through external supports or installed-label terminals. An enabled command $(S,\ell)$ exists with $S\subseteq A$ and the same abstract successor.
\end{enumerate}
Independently, for every interface $s$ and formal $K\subseteq\calL$, a module over $K$ rooted at $s$ exists exactly when some $S\in\mathfrak D(s)$ satisfies $S\subseteq K$. Every support carries a regular relative certificate. In particular,
\begin{equation}
 \ell\in\En_{\calP}(K)
 \quad\Longleftrightarrow\quad
 \exists S\subseteq K:\ (S,\ell)\in\calH_{\calP}.
 \label{eq:compile-exact}
\end{equation}
If the downstream network changes without creating a return path into $C$, the local contracts remain valid. Substituting the completed network's exact exit-support families and witnesses into~\eqref{eq:supports} yields the exact supports and certificates of the reused component within the completed specification. At an installable entry $s_\ell$, these supports characterize exactly when the candidate label $\ell$ is available as a one-step abstract transition in every graph compatible with the completed specification.
\end{theorem}
\begin{proof}
Proceed by reverse topological induction on the component quotient, assuming downstream interfaces already have exact support families and certificate witnesses.

\emph{Local contract composition.}

For soundness, attach a copy of the corresponding downstream certificate at each open exit, rename its local variables to avoid collisions, and apply the recorded boundary map. Collect the labels required by the local-network witness and all attached continuations into one support set. The Section~\ref{sec:plant} conditions preserve local checks; infinite branches remain local or enter a valid continuation and progress, while every finite branch terminates successfully. The result is a relative certificate, valid for any larger $K$ by support monotonicity.

\emph{Local contract decomposition.} Separate a valid module over $K$ at the first edges leaving $C$. Its local part uses only support labels in $K$ and inherits the progress condition, hence defines a feasible pair $(D_0,E_0)$ with $D_0\subseteq K$. With no return path, each detached continuation lies downstream (in $\mathcal B$ for a downstream completion) and, by induction, has a compiled minimal support in $K$; repeated boundaries receive renamed copies through their recorded maps. Choose an inclusion-minimal feasible pair $(D^\star,E^\star)$ among those with $D^\star\subseteq D_0$ and $E^\star\subseteq E_0$. Any strictly smaller feasible pair would also lie below $(D_0,E_0)$, so $(D^\star,E^\star)$ is globally minimal and is retained in $\mathfrak C(s)$. The detached continuations provide supports in $K$ for all exits in $E^\star$, so~\eqref{eq:supports} retains a support in $K$.

\emph{Global compilation.} Apply the preceding local result in reverse component-quotient order. This gives termination, regular certificate witnesses, and the support characterization at every interface, including the installable-entry equivalence~\eqref{eq:compile-exact}.

\emph{Certified refinement and abstraction completeness.} For an enabled command $h=(S,\ell)$ at $K=\alpha_{\calP}(G)$, choose matching parent vertices. Every label in $S$ is used; otherwise the same witness would certify a proper subset of $S$, contradicting minimality. Bind each label in $S$ to the graph vertex selected by $\sigma$. Occurrence-invariant rebinding preserves verifier acceptance, fixed background certificates remain unchanged, and the resulting concrete parent set is exactly $\sigma(S)$. This gives~\eqref{eq:refinement-step}, also when $\ell\in K$.

Conversely, a $\calP$-admissible input certificate is represented by a module over its used support-label set $A\subseteq K$. Completeness supplies a compiled $(S,\ell)$ with $S\subseteq A$. It is enabled and has the same installed label and abstract successor. Its retained certificate may differ from the original and needs no additional support label.
\end{proof}

The abstraction $\alpha_{\calP}(G)$ forgets certificate identity and history but preserves exactly the finite candidate-label trajectories. Compatible graphs with the same abstraction therefore admit the same trajectories. Planning may be performed on the finite command system, while each enabled command is realized through its retained certificate and actual parents in $G$.

\subsection{Target-reaching state feedback}
The planning rounds below identify all reachable labels. The retained commands induce an acyclic support-to-output dependency graph, so backtracking from $g$ yields commands whose supports become available before execution.
\begin{enumerate}
\item Return the empty sequence if $g\in K_0$. Otherwise, compute the planning rounds $j=0,1,\ldots$,
\begin{equation}
 K_{j+1}=K_j\cup\En_{\calP}(K_j),
 \label{eq:iteration}
\end{equation}
to their first fixed point $K_\infty$. For each $\ell\in K_{j+1}\setminus K_j$, retain one compiled command $(S_\ell,\ell)$ with $S_\ell\subseteq K_j$ and its certificate witness.
\item If $g\notin K_\infty$, report failure within $\calP$. Otherwise, follow the recorded supports backward from $g$, stopping at $K_0$. Let $\calH_g$ be the encountered command set, with a fixed ordering.
\item Start execution at $G=G_0$. At the current graph, read $K=\alpha_{\calP}(G)$. Stop when $g\in K$; otherwise select the first retained command whose support is available and whose label is not installed:
\begin{equation}
 \kappa(K)=(S,\ell)\in\calH_g,\qquad
 S\subseteq K,\quad \ell\notin K.
 \label{eq:policy}
\end{equation}
Choose a matching parent map $\sigma$ as in Theorem~\ref{thm:compile}, set $P=\sigma(S)$ and $\pi=\pi_{S,\ell}^{\sigma}$, and execute $u=(\ell,P,\pi)$. Repeat.
\end{enumerate}

\emph{Closed-loop guarantee.} Adding available labels never disables a module because unused labels are permitted; hence $\En_{\calP}$ is monotone and finiteness gives $K_\infty$. Each planning round is realized using earlier-round parents. Conversely, induction along any finite sequence of $\calP$-admissible inputs keeps every installed label in $K_\infty$, so $K_\infty$ is exactly the reachable label set. Each command's support labels precede its output, so this graph is acyclic. Before $g$ is installed, some retained command $(S,\ell)\in\calH_g$ satisfies $S\subseteq K$ and $\ell\notin K$, and is therefore enabled. Theorem~\ref{thm:compile} realizes its input for any matching parent choice. Each execution adds a new label, so a reachable $g$ is installed after at most $|\calL\setminus K_0|$ updates.

\section{Logical Instantiation and Reachability Gap}
\subsection{A Transitive-Closure Instance}
We now instantiate the control framework with the transitive-closure calculus $\mathsf{TC}_G$. In this instance, a node label is a closed relation statement. A local block is a finite acyclic cut-free derivation fragment; regular recursion arises only by connecting its listed ports. A module boundary is written as a sequent, with temporary assumptions on the left and the goal on the right. Recursive validity is checked by the cyclic-proof trace condition. Connecting an independently certified helper to a block that invokes it is the logical cut rule. This instance isolates the control effect of intermediate installation: the target is unavailable in one $\calP$-admissible update from the empty state, but one helper installation activates a second target-reaching command.

Let $a,b$ be binary relation symbols. Write $+$ for union, juxtaposition for composition, and a superscript $+$ for positive transitive closure. Logically, union is disjunction and composition existentially quantifies the intermediate endpoint. For relation expressions $F_1,F_2$, write $F_1\le F_2$ for $\forall x\forall y\,[F_1(x,y)\to F_2(x,y)]$. Set
\begin{equation}
 A=a^+,\quad Q=(bA)^+,\quad T=aa+aba,\quad R=A(Q+a).
 \label{eq:example}
\end{equation}
The target is $g:(T^+\le R)$: every nonempty path of $T$ steps belongs to $R$. The helper $\mu:(TR\le R)$ states that one leading $T$ step preserves membership in $R$. Together with the base case $T\le R$, it supplies the induction step for the target.

Take $\calL=\{\mu,g\}$, empty background, and empty $G_0$. Install $\mu$ with certificate $\pi_\mu$ at vertex $v_\mu$, and then construct a target certificate $\pi_{g\mid\mu}$ using $v_\mu$ as parent. The two inputs are
\begin{equation}
 u_1=(\mu,\varnothing,\pi_\mu),\qquad
 u_2=(g,\{v_\mu\},\pi_{g\mid\mu}).
 \label{eq:example-inputs}
\end{equation}
Their available sets are $\varnothing,\{\mu\},\{\mu,g\}$.

To establish the two-update upper bound, we construct the helper and target certificates in $\mathsf{TC}_G$ using its closure and identity rules together with the first-order rules that expand quantification and relation composition~\cite[Def.~3.4, Fig.~2, and Conv.~3.11]{girlando}.

Let $x,y,z$ be free parameters. Three types of auxiliary interfaces are used: $H$ appends an $a$ edge to an $A$ path; $J$ certifies that a $T^+$ path lies in $R$ when the helper $\mu$ is available; and $I_Z$ is the identity interface for $Z\in\{A,Q\}$. Write $I_A$ and $I_Q$ for its two instances. In sequent notation, besides the installable entries $s_\mu,s_g$, use
\begin{align*}
 H&:\ A(x,y),a(y,z)\Rightarrow A(x,z),\\
 J&:\ \mu,T^+(x,y)\Rightarrow R(x,y),\\
 I_Z&:\ Z(x,y)\Rightarrow Z(x,y),\qquad Z\in\{A,Q\}.
\end{align*}
Only $s_\mu$ and $s_g$ are installable entries.

The $H$ block appends an $a$ edge to an $A$ path. Its base case expands the closure definition twice; its recursive case removes the first edge and recurs on the shorter path, marking trace progress. Each $I_Z$ block preserves the same path relation on both sides; the $I_Q$ block invokes the $I_A$ block, and identity accepts the remaining matching atomic obligations.

The helper block at $s_\mu$ proves $TR\le R$ by splitting $T=aa+aba$ and $R=A(Q+a)$. Let $z_T$ end the leading $T$ step and $t$ end the following $A$ prefix; the suffix is $Q(t,y)$ or $a(t,y)$. The $aa$ case extends the $A$ path, while the $aba$ case uses its first $a$ endpoint as the witness for $R$. For a $Q=(bA)^+$ suffix, it prepends one $bA$ path segment and reuses the remaining $Q$ suffix. For an $a$ suffix, the $H$ block absorbs that edge into the $A$ prefix; the helper then introduces one $bA$ path segment. Identity accepts the remaining terminal obligations. Thus it has ports $H,I_A,I_Q$ and no external support requirement.

With $\mu$ installed, the $J$ block performs induction on $T^+$. The base case chooses the first $a$ endpoint in either alternative of $T$ as the witness for $R$. For the recursive case, let $w$ be fresh and set $\Gamma_w=\{\mu,T(x,w),T^+(w,y)\}$. The recursive call certifies $R(w,y)$ for the remaining suffix, while $T(x,w)$ is the first step. Hence
\[
\begin{aligned}
 T(x,w),\ R(w,y)
 &\xrightarrow{\text{compose at }w}(TR)(x,y),\\[-1mm]
 (TR)(x,y)
 &\xrightarrow{\mu:\,TR\le R}R(x,y).
\end{aligned}
\]
The first arrow composes the first step with the certified suffix, and the second applies the installed helper. These arrows abbreviate derived quantifier and propositional inferences under $\Gamma_w$: the first expands relation composition at $w$, and the second instantiates $\mu$. The recursive call reuses the $J$ block with $x$ replaced by $w$; $T(x,w)$ remains available but unused there. The $I_A$ and $I_Q$ blocks handle the remaining identity obligations. The recorded trace map marks the left unfolding $T^+(x,y)\to T^+(w,y)$ as progress, corresponding to removal of the leading $T$ step. The target block therefore proves $g$ from the installed helper $\mu$; in sequent notation, its relative certificate is $\mu\Rightarrow g$.

Let $\calS=\{s_\mu,s_g,H,J,I_A,I_Q\}$, let $\calR$ contain one checked block rooted at each listed interface, and set $\calP=(\calL,\calS,\calR)$. Each block is a finite acyclic record of checked rule instances; all recursion is through the listed ports with their recorded substitutions and trace maps.

Weakening, contraction, capture-avoiding substitution, and occurrence-invariant closed-label rebinding supply the Section~\ref{sec:plant} composition and binding hypotheses. In particular, copied variables remain fresh, every recursive component progresses, and the acyclic component quotient prevents a downstream path from returning to a local component. Applying Theorem~\ref{thm:compile} gives
$\mathfrak D(s_\mu)=\{\varnothing\}$ and
$\mathfrak D(s_g)=\{\{\mu\},\{g\}\}$.
The command $(\{g\},g)$ is the self-loop for an already installed target; the target-reaching construction selects $(\varnothing,\mu)$ and then $(\{\mu\},g)$. Their retained certificates realize~\eqref{eq:example-inputs}, with the helper support bound to $v_\mu$.

The two inputs give an upper bound of two. Here \emph{regular} means finitely represented cyclic, whereas \emph{cut-free} means that no logical cut is used. Under the extension condition below, known nonprovability rules out a one-update solution~\cite[Lem.~3.13 and proof of Thm.~3.7]{girlando}.
\begin{proposition}[Two-installation reachability gap]
\label{prop:gap}
Let $\calP^+\supseteq\calP$ be any finite extension using the same verifier and axioms and empty background, and suppose it retains the two constructed modules. In addition, suppose every one-update certificate available from the empty installed-label set expands to a regular cut-free $\mathsf{TC}_G$ proof. From the empty certified graph, the minimum number of installations reaching $g$ is two.
\end{proposition}
\begin{proof}
The retained modules realize~\eqref{eq:example-inputs}, so two installations suffice. A one-installation solution would expand to a closed regular cut-free proof of $g$. The cited inversion theorem reduces any such proof to a known path-inclusion obligation, sequent~(3) in the reference~\cite[Prop.~3.8]{girlando}. Lemma~3.13 and the proof of Theorem~3.7 of that reference show that no regular cut-free certificate can satisfy that obligation. Hence one installation is impossible, independently of the additional cut-free constructions. The target is initially absent, completing the minimum claim.
\end{proof}

\subsection{Verification}
The theorems are analytic; computation checked finite compiler instances and replayed witnesses. Each test used one tracked trace and required recurring progress on infinite branches. The reported set comprised 22 bounded-exhaustive one-candidate, 441 bounded-exhaustive two-candidate, 80 pseudorandom (seed 20261123), and nine targeted specifications. Across 5,810 queries, compilation agreed with a finite-state recurring-progress solver (a B\"uchi solver), and all 1,526 witness replays succeeded. A separate implementation checked only the example's rules, parameters, trace maps, and contracts.

\section{Conclusion}
We establish causal realization, exact abstraction/refinement with local reuse, finite-time feedback, and a strict two-update gap.

\end{document}